\documentclass{article_saj}
\usepackage{graphicx,saj,multicol,subeqnarray}
\usepackage{natbib}
\usepackage{float}
\usepackage{xcolor}
\usepackage{widetext}
\usepackage{url}
\usepackage{bm}
\usepackage{tikz} 
\usepackage{pifont} 
\usepackage{amsfonts}
\usepackage{amssymb}
\usepackage{amsmath,upgreek}
\usepackage{titlesec}
\usepackage[nolist]{acronym}
\usepackage{comment}
\usepackage{booktabs} 
\usepackage{threeparttable} 
\usepackage{subcaption}
\usepackage{changepage}
\usepackage{footnote}

\def\point#1{\hbox{\setbox7=\hbox to0.6em{\hfil.\hfil}%
\setbox8=\hbox to0.5em{\hfil$^{#1}$\hfil}%
\box7\kern-0.5em\box8}}

\def\pointmin#1{\hbox{\setbox2=\hbox to0.8em{\hfil.\hfil}%
\setbox3=\hbox to0.6em{\hfil$^{#1}$\hfil}%
\box2\kern-.7em\box3}}

\def\mmm{\pointmin{\mathrm{m}}\kern.15em}

\titlelabel{\thetitle.\quad}
\definecolor{xlinkcolor}{cmyk}{1,0.6,0,0}
\usepackage[bookmarks=false,         
     pdfnewwindow=true,      
     colorlinks=true,    
     linkcolor=xlinkcolor,     
     citecolor=xlinkcolor,     
     filecolor=xlinkcolor,  
     urlcolor=xlinkcolor,      
final=true
]{hyperref}

\def\papertype{\ \hfill\ Original Scientific Paper}

\def\udc{52}
\newcommand{\ergcm}[1]{erg~cm$^{-2}$ s$^{-1}$}

\def\arcmin{\hbox{$^\prime$}}
\def\arcsec{\hbox{$^{\prime\prime}$}}

\newcommand{\farcs}{\mbox{\ensuremath{.\!\!^{\prime\prime}}}}

\begin{acronym}[AWGN]
\acro{2MASS}{Two Micron All Sky Survey}
\acro{2MASX}{Two Micron All Sky Survey Extended Source Catalogue}
\acro{30Dor}[30 Dor]{30~Doradus}
\acro{AeReS}{Aegean Residual}
\acro{AGN}{active galactic nucleus}
\acro{ALMA}{Atacama Large Millimeter Array}
\acro{ARC}{Australian Research Council}
\acro{ATCA}{Australia Telescope Compact Array}
\acro{ATESP}{Australia Telescope ESO Slice Project}
\acro{ATNF}{Australia Telescope National Facility}
\acro{ATOA}{Australia Telescope Online Archive}
\acro{AT20G}{Australia Telescope 20 GHz Survey}
\acro{ASKAP}{Australian Square Kilometre Array Pathfinder}
\acro{BETA}{Boolardy Engineering Test Array}
\acro{BGG}{Brightest Galaxy Group}
\acro{BL}[BL Lac]{BL Lacertae Objects}
\acro{CASS}{CSIRO Astronomy and Space Science}
\acro{CABB}{Compact Array Broadband Back-end}
\acro{CARTA}{Cube Analysis and Rendering Tool for Astronomy}
\acro{CASDA}{CSIRO ASKAP Science Data Archive}
\acro{CC}{core-collapse}
\acro{CHII}[{\sc CHii}]{Compact \textsc{Hii}}
\acro{CIE}{collisional ionisation equilibrium}
\acro{CSM}{circumstellar material}
\acro{CMB}{Cosmic Microwave Background}
\acro{CSIRO}{Australian Commonwealth Scientific and Industrial Research Organisation}
\acro{CSS}{Compact Steep-Spectrum}
\acro{CTA}{Cherenkov Telescope Array}
\acro{DESI}{Dark Energy Spectroscopic Instrument}
\acro{DS9}[\textsc{DS9}]{\textsc{SAOImage DS9}}
\acro{DSS}{Digital Sky Survey}
\acro{DSA}{diffuse shock acceleration}
\acro{EBHIS}{Effelsberg--Bonn H\,{\sc i} Survey}
\acro{EM}{Electromagnetic}
\acro{EMU}{Evolutionary Map of the Universe}
\acro{eRASS}{{\it eROSITA} All-Sky Survey}
\acro{ev}[eV]{electronvolt\acroextra{: 1 eV $\approx 1.6 \times 10^{-19}$ J}}
\acro{eROSITA}{extended R\"Ontgen Survey with an Imaging Telescope Array}
\acro{EVLA}{The Expanded Very Large Array}
\acro{FAST}{The Five-hundred-meter Aperture Spherical radio Telescope}
\acro{Fermi-LAT}{Fermi Large Area Telescope}
\acro{FIR}{Far Infrared}
\acro{FITS}[\textsc{Fits}]{Flexible Image Transport System}
\acro{FRB}{Fast Radio Bursts}
\acro{FRED}{fast-rise, exponential-decay}
\acro{FSRQ}{Flat Spectrum Radio Quasars}
\acro{FUSE}{Far Ultraviolet Spectroscopic Explorer}
\acro{FWHM}{Full Width at Half-Maximum}
\acro{GASS}{Galactic All-Sky Survey}
\acro{GLEAM}{GaLactic and Extragalactic All-sky MWA}
\acro{GLEAM-X}{GaLactic and Extragalactic All-sky MWA eXtended}
\acro{GLAREs}{Galaxies with Large-scale Ambient Radio Emission}
\acro{GPS}{Gigahertz Peak Spectrum}
\acro{HEMT}{High Electron Mobility Transistor}
\acro{HERITAGE}{HERschel Inventory of The Agents of Galaxy Evolution}
\acro{H.E.S.S.}{High Energy Stereoscopic System}
\acro{HFP}[HFP]{High-Frequency Peaker}
\acro{HPBW}{Half Power Beam Width} 
\acro{HzRGs}{High Redshift Radio Galaxies}
\acro{pHFP}[pHFP]{Potential High Frequency Peaker}
\acro{HI}[H{\sc i}]{Neutral Atomic Hydrogen} 
\acro{HST}{\textit{Hubble Space Telescope}}
\acro{ICM}{intracluster medium}
\acro{IAU}{International Astronomical Union}
\acro{IFRSs}{Infrared Faint Radio Sources}
\acro{ISM}{interstellar medium}
\acro{IFRS}{Infrared Faint Radio Source}
\acro{IR}{infrared}
\acro{JY}[Jy]{Jansky\acroextra{, 1 Jy = $10^{-26} \times \mathrm{W~ m}^{-2}~\mathrm{Hz}^{-1}$}} 
\acro{LOFAR}{LOw Frequency ARray}
\acro{LLAGN}{low-luminosity active galactic nuclei}
\acro{LINER}{Low-Ionisation Narrow Emission-Line Region}
\acro{LLS}{Largest Linear Size}
\acro{LFAA}{Low-Frequency Aperture Array}
\acro{LMC}{Large Magellanic Cloud}
\acro{LSO}[LSOs]{Large Scale Objects}
\acro{MACHO}{Massive Astrophysical Compact Halo Objects}
\acro{MAGMA}{Magellanic Mopra Assessment}
\acro{MC}[MC]{Magellanic Cloud}
\acro{MS}[MS]{Magellanic Stream} 
\acro{MB}[MB]{Magellanic Bridge} 
\acro{MCELS}{Magellanic Cloud Emission Line Survey}
\acro{MIR}{mid-infrared}
\acro{MSX}[{\it MSX}]{{\it Midcourse Space Experiment}}
\acro{MW}{Milky Way}
\acro{MIPS}{Multiband Imaging Photometer}
\acro{MIRIAD}[\textsc{Miriad}]{Multichannel Image Reconstruction, Image Analysis and Display}
\acro{MIT}{Massachusetts Institute of Technology}
\acro{MM}{mixed-morphology}
\acro{MOST}{Molonglo Observatory Synthesis Telescope}
\acro{MQS}{Magellanic Quasars Survey}
\acro{MRC}{Molonglo Reference Catalogue of Radio Sources}
\acro{MT-MFS}{Multi-Term Multi-Frequency Synthesis}
\acro{MWA}{Murchison Widefield Array}
\acro{NED}{NASA/IPAC Extragalactic Database}
\acro{NEI}{non-equilibrium ionisation}
\acro{NRAO}{National Radio Astronomy Observatory}
\acro{NVSS}{NRAO VLA Sky Survey}
\acro{OPAL}{Online Proposal Applications \& Links}
\acrodefplural{ORC}{odd radio circles}
\acro{ORC}{odd radio circle}
\acro{OVV}{Optically Violent Variable Quasars}
\acro{PACS}{Photodetector Array Camera and Spectrometer}
\acro{PAF}{Phased Array Feed}
\acro{pc}{parsec\acroextra{: 1 pc $\simeq 3.09 \times 10^{16}$ m}}
\acro{PMN}{Parkes-MIT-NRAO}
\acro{PN}{planetary nebula}
\acrodefplural{PN}[PNe]{planetary nebulae}
\acro{PWN}{pulsar wind nebula}
\acrodefplural{PWN}[PWNe]{pulsar wind nebulae}
\acro{RACS}{Rapid ASKAP Continuum Survey}
\acro{RN}{reflection nebula}
\acrodefplural{RN}[RNe]{reflection nebulae}
\acro{QSO}{Quasi-Stellar Object}
\acro{RA}{Right Ascension}
\acro{RFI}{Radio-Frequency Interference}
\acro{RIAF}{radiatively inefficient accretion flow}
\acro{RMS}{Root Mean Squared}
\acro{RM}{rotation measure}
\acro{SAGE}{Surveying the Agents of a Galaxy’s Evolution}
\acro{SARAO}{South African Radio Astronomy Observatory}
\acro{SD}{single-degenerate}
\acro{SDSS}{Sloan Digital Sky Survey}
\acro{SED}{spectral energy distribution}
\acro{SI}[$\alpha$]{Spectral Index\acroextra{, $S \propto \nu^\alpha$}}
\acro{SHS}{SuperCOSMOS H$\alpha$ Survey}
\acro{SKA}{Square Kilometre Array}
\acro{SMASH}{Survey of the MAgellanic Stellar History}
\acro{SMBH}{supermassive black hole}
\acro{SMBBH}{super massive binary black hole}
\acro{POSSUM}{Polarisation Sky Survey of the Universe's Magnetism}
\acro{SMGPS}{SARAO MeerKAT Galactic Plane Survey}
\acro{SMC}{Small Magellanic Cloud}
\acrodefplural{SN}[SNe]{supernovae}
\acro{SN}{supernova}
\acro{SNR}{supernova remnant}
\acro{SPIRE}{Spectral and Photometric Imaging Receiver}
\acro{SUMSS}{Sydney University Molonglo Sky Survey}
\acro{TOPCAT}[\textsc{Topcat}]{Tool for OPerations on Catalogues And Tables}
\acro{TDE}{tidal disruption event}
\acro{USS}{Ultra Steep Spectrum}
\acro{UV}{ultra-violet}
\acro{YSOs}{young stellar objects}
\acro{WBAC}{Wide-Band Analogue Correlator}
\acro{WIFES}[WiFeS]{Wide-Field Spectrograph}
\acro{WISE}{Wide-Field Infrared Survey Explorer}
\acro{VAST}{ASKAP Variables and Slow Transients}
\acro{VLBI}{Very Long Baseline Interferometry} 
\acro{VLSR}[\textbf{$v_{lsr}$}]{Velocity in the Line of Sight}
\acro{WR}{Wolf-Rayet}
\acro{DR2}{Data Release 2}
\acro{DR3}{Data Release 3}
\acro{LBV}{Luminous Blue Variable}
\acro{RSG}{Red Supergiant}
\acro{GMRT}{Giant MetreWave Radio Telescope}
\acro{UGC}{Unresolved Galaxy Classifier}
\acro{SVM}{Support Vector Machines}
\acro{ZAMS}{zero-age main-sequence}
\end{acronym}

\begin{document}

\parindent=.5cm
\baselineskip=3.8truemm
\columnsep=.5truecm
\newenvironment{lefteqnarray}{\arraycolsep=0pt\begin{eqnarray}}
{\end{eqnarray}\protect\aftergroup\ignorespaces}
\newenvironment{lefteqnarray*}{\arraycolsep=0pt\begin{eqnarray*}}
{\end{eqnarray*}\protect\aftergroup\ignorespaces}
\newenvironment{leftsubeqnarray}{\arraycolsep=0pt\begin{subeqnarray}}
{\end{subeqnarray}\protect\aftergroup\ignorespaces}
%


\markboth{\eightrm ASKAP DETECTION OF SN\,2024uwq} 
{\eightrm M. D. FILIPOVI\'C {\lowercase{\eightit{et al.}}}}

\begin{strip}

{\ }

\vskip-3cm

\publ

\type

{\ }


\title{ASKAP detection of the Type\,IIb supernova SN\,2024uwq in NGC\,6902}


\authors{
M. D. Filipovi{\' c}$^1$, 
A. Brunetti$^{1,2}$,
R. Z. E. Alsaberi$^{1,9}$,
A. C. Bradley$^{1,3}$,
}
\authors{
R. Kothes$^{4,5}$,
S. F. Rahman$^{6}$
G. Rowell$^{7}$,
Z. J. Smeaton$^{1,3}$
D. Uro\v sevi\'c$^{8}$,
}



\address{$^{1}$Western Sydney University, Locked Bag 1797, Penrith South DC, NSW 2751, Australia}
\address{$^{2}$Dipartimento di Fisica, Università di Torino, via P. Giuria 1, I–10125 Torino, Italy}
\address{$^{3}$Australia Telescope National Facility, CSIRO, Space and Astronomy, PO Box 76, Epping, NSW 1710, Australia}
\address{$^{4}$Dominion Radio Astrophysical Observatory, Herzberg Astronomy \& Astrophysics, National Research Council Canada, 717 White Lake Road, Kaleden, BC V0H1K0, Canada}
\address{$^{5}$Department of Physics, University of Alberta, Edmonton, Alberta, T6G 2E1, Canada}
\address{$^{6}$SBASSE at Lahore University of Management Sciences, LUMS, 54792, Lahore, Pakistan}
\address{$^{7}$School of Physics, Chemistry and Earth Sciences, The University of Adelaide, Adelaide, 5005, Australia}
\address{$^{8}$Department of Astronomy, Faculty of Mathematics, University of Belgrade, Studentski trg 16, 11000 Belgrade, Serbia}
\address{$^{9}$Faculty of Engineering, Gifu University, 1-1 Yanagido, Gifu 501-1193, Japan}

\Email{m.filipovic@westernsydney.edu.au}
\vskip-3mm


\dates{December 10, 2026}{December 22, 2026}
\vskip-5mm


\summary{
We report the serendipitous radio-continuum detection of the Type\,IIb SN\,2024uwq in NGC\,6902 using \ac{ASKAP} \ac{VAST} and \ac{EMU} observations. The 887.5-MHz \ac{VAST} light curve reveals substantial post-explosion brightening, reaching 2.6\,mJy at 240--320 days, followed by a gradual decline. At a distance of $36.79\pm1.64$\,Mpc, this corresponds to an observed spectral luminosity of $L_{887.5}=(4.21\pm0.62)\times10^{27}$ \,erg\,s$^{-1}$\,Hz$^{-1}$.
Subtracting the pre-explosion baseline of $0.70\pm0.08$\,mJy yields an estimated \ac{SN} peak flux density of $1.90\pm0.31$\,mJy and luminosity of $L_{\textrm {SN\,887.5}}=(3.08\pm0.58)\times10^{27}$ \,erg\,s$^{-1}$\,Hz$^{-1}$. 
Subsequent \ac{EMU} observations at 943\,MHz detect continued emission in November 2026, more than two years after the explosion.
The observed evolution is consistent with synchrotron emission from continued shock interaction with \ac{CSM}.}

\keywords{supernovae: individual: SN\,2024uwq -- radio continuum: transients -- galaxies: NGC\,6902}
\vskip-5mm

\end{strip}
\tenrm

\section{INTRODUCTION}
 \label{sec:introduction}
\indent

\acresetall
Radio-continuum observations of core-collapse \acp{SN} probe the interaction between expanding ejecta and the \ac{CSM}, providing insights into progenitor mass-loss histories \citep{book1,book2}. Type\,IIb \acp{SN}, characterised by the transition from hydrogen-rich to helium-dominated spectra, originate from partially stripped progenitors, often associated with binary interactions. Radio observations of events such as SN\,1993J, SN\,2011dh and SN\,2013df reveal diverse luminosities and evolutionary timescales \citep{Weiler2007,Krauss2012,Maeda2015}.

\begin{figure}[ht!]
\centering
\includegraphics[width=\linewidth]{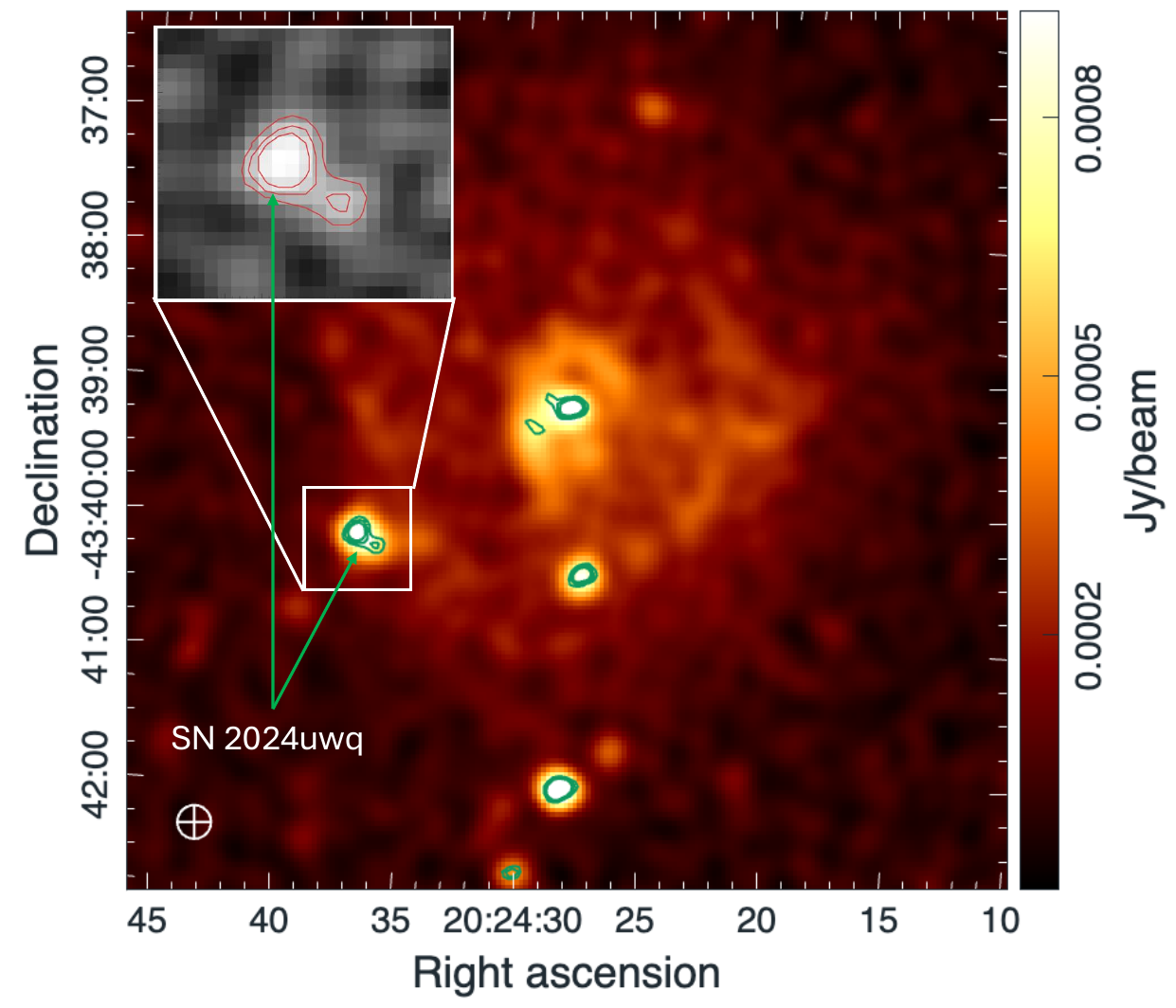}
\vskip-2mm
\caption{EMU 943-MHz radio-continuum image of NGC\,6902 showing SN\,2024uwq. High resolution image inset and contours are 0.3, 0.4 and 0.5\,mJy\,beam$^{-1}$. The synthesised beam of 15\arcsec\ is shown at the bottom left.}
\vskip-5mm
\label{fig:1}
\end{figure}

SN\,2024uwq was discovered in NGC\,6902 on 7$^{\textrm {th}}$~September~2024 and classified as a Type\,IIb \ac{SN} \citep{TNS2024uwq}. Optical observations revealed a double-peaked light curve and a partially stripped progenitor, possibly a blue or yellow supergiant affected by binary interaction \citep{Subrayan2025}. Here, we investigate the radio-continuum evolution of SN\,2024uwq using archival and recent \ac{ASKAP} observations from the \ac{RACS}, \ac{VAST} and \ac{EMU} surveys, spanning the period before and after the explosion (\href{https://www.astronomerstelegram.org/?read=17531}{ATel\#17531} and \href{https://www.astronomerstelegram.org/?read=18154}{18514}).

\section{OBSERVATIONS}
\label{sec:observations}

Radio emission at the position of SN\,2024uwq was serendipitously identified in \ac{EMU} observations, prompting a search of archival \ac{VAST} data to investigate its evolution before and after the explosion.

\subsection{\ac{EMU} 943\,MHz observations}
\label{subsec:EMU}

NGC\,6902 was observed by \ac{EMU} \citep{2025PASA...42...71H} on 8 and 19 November 2026 (SB89863 and SB90106) at 943\,MHz, with a 288-MHz bandwidth and approximately 10\,h integration per observation. Standard ASKAPsoft processing \citep{Guzman2019} produced continuum images convolved to a 15\arcsec$\times$15\arcsec\ beam, with a local \ac{RMS} noise of 25--30\,$\mu$Jy\,beam$^{-1}$.
High-resolution images (7\arcsec--10\arcsec) resolve the emission at the \ac{SN} position from a neighbouring compact source to the southwest (Figure~\ref{fig:1}). These images were used to examine source morphology, while flux densities were measured from the standard convolved images.
No significant linear or circular polarisation was detected at the \ac{SN} position in the available \ac{POSSUM} \citep{2025PASA...42...91G} and
\ac{EMU} polarisation data.

\subsection{\ac{VAST} search}
\label{subsec:vast}

\begin{figure*}[ht!]
\centering
\includegraphics[width=\linewidth]{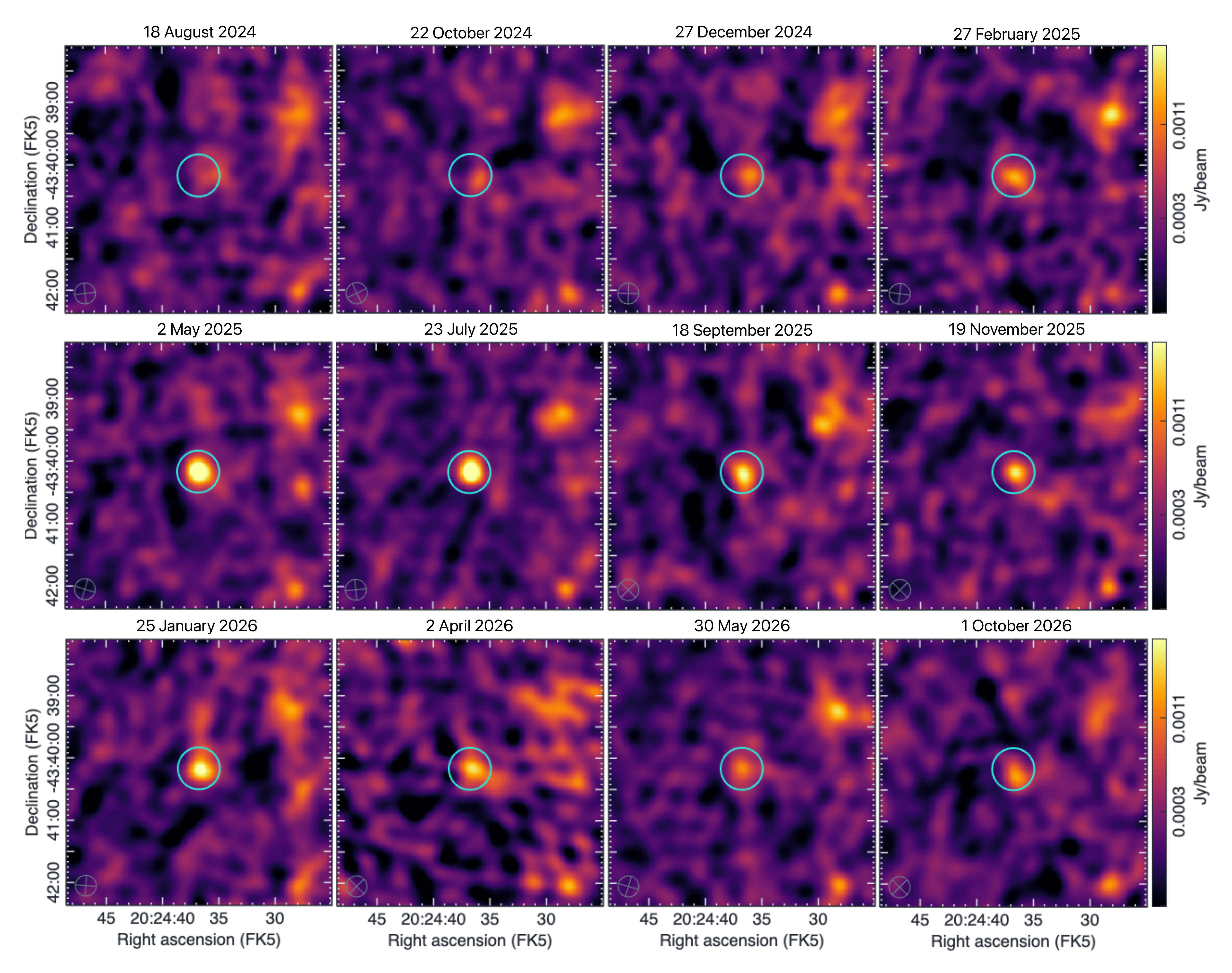}
\vskip-4mm
\caption{
Sequence of \ac{VAST} images of SN\,2024uwq (2024--2026), convolved to a common 20\farcs2$\times$20\farcs2 beam. The cyan circle marks the optical SN position. All images use the same linear scaling, illustrating the radio brightening and subsequent decline.
}
\label{fig:4}
\end{figure*}

We examined 18 \ac{VAST} \citep{Murphy2021} observations from July 2023 to October 2026 at 887.5\,MHz. All images were convolved to a common
20\farcs2$\times$20\farcs2 beam. 
Seven pre-explosion \ac{VAST} measurements yield an inverse-variance-weighted baseline of $S_{\rm baseline}=0.70\pm0.08$\,mJy, including persistent neighbouring and host-galaxy emission. This baseline was subtracted from post-explosion measurements to estimate the variable \ac{SN} component, without separately subtracting the southwestern source.
The measured flux density increased to $\sim2.6$\,mJy in May--July 2025 before declining. The observations are summarised in Table~\ref{Table:VAST} and
Figures~\ref{fig:3} and \ref{fig:4}.

\begin{table}[ht!]
\small\centering
\caption{
Measured (not baseline-subtracted) flux densities at the position of SN\,2024uwq from \ac{VAST} and \ac{EMU}. The \ac{VAST} images have a common 20\farcs2$\times$20\farcs2 beam. Uncertainties include the local \ac{RMS} and 10\% flux calibration error (Section~\ref{subsec:photometry}). }
\vskip-2mm
\begin{tabular}{l c c c}
\hline
ASKAP & Date & Flux density & RMS \\
Survey & & (mJy) & (mJy/beam) \\\hline
VAST & 01/07/2023 & $0.80\pm0.31$ & 0.30 \\
VAST & 05/07/2023 & $0.60\pm0.19$ & 0.18 \\
VAST & 30/08/2023 & $0.80\pm0.22$ & 0.20 \\
VAST & 28/10/2023 & $0.80\pm0.23$ & 0.21 \\
VAST & 22/04/2024 & $0.50\pm0.16$ & 0.15 \\
VAST & 19/06/2024 & $1.00\pm0.22$ & 0.20 \\
VAST & 18/08/2024 & $0.70\pm0.17$ & 0.15 \\
VAST & 22/10/2024 & $0.80\pm0.21$ & 0.19 \\
VAST & 27/12/2024 & $1.10\pm0.29$ & 0.27 \\
VAST & 27/02/2025 & $1.40\pm0.26$ & 0.22 \\
VAST & 02/05/2025 & $2.60\pm0.39$ & 0.29 \\
VAST & 23/07/2025 & $2.60\pm0.31$ & 0.16 \\
VAST & 18/09/2025 & $1.80\pm0.35$ & 0.30 \\
VAST & 19/11/2025 & $1.70\pm0.22$ & 0.14 \\
VAST & 25/01/2026 & $2.00\pm0.32$ & 0.25 \\
VAST & 02/04/2026 & $1.60\pm0.31$ & 0.27 \\
VAST & 30/05/2026 & $1.20\pm0.27$ & 0.24 \\
VAST & 01/10/2026 & $1.30\pm0.29$ & 0.26 \\
EMU & 08/11/2026 & $1.10\pm0.11$ & 0.03 \\
EMU & 19/11/2026 & $1.10\pm0.11$ & 0.03 \\
\hline
\end{tabular}
\label{Table:VAST}
\vskip-7mm
\end{table}

\subsection{Source measurement}
\label{subsec:photometry}

Radio-source positions and flux densities were measured from primary-beam-corrected \ac{EMU} and \ac{VAST} continuum images using \ac{CARTA}. The \ac{VAST} images were convolved to a common beam for consistent multi-epoch measurements. Flux-density uncertainties combine the local image \ac{RMS} noise and an adopted 10\% absolute calibration uncertainty in quadrature $\sigma_{S_\nu} = \sqrt{\sigma_{\rm RMS}^{2}+(0.1S_\nu)^{2}}$ \citep{2022MNRAS.512..265F,2026PASA...43...43F}.

The radio emission near SN\,2024uwq comprises two compact components: one coincident with the optical \ac{SN} position and a weaker source to the southwest (Figure~\ref{fig:1}). The radio centroid is located at $\alpha_{\textrm J2000}=20^{\textrm h}24^{\textrm m}36.752^{\textrm s}$ and $\delta_{\textrm J2000}=-43^\circ40\arcmin09\farcs45$, compared with the optical position of $\alpha_{\textrm J2000}=20^{\textrm h}24^{\textrm m}36.770^{\textrm s}$ and $\delta_{\textrm J2000}=-43^\circ40\arcmin10\farcs13$. The resulting separation of $\sim0\farcs71$ is well within the \ac{ASKAP} beam and consistent with astrometric uncertainties \citep{2025PASA...42...71H}.

After accounting for the neighbouring southwestern component ($\sim0.45$\,mJy), we estimate a 943-MHz flux density of $\sim1.1$\,mJy at the \ac{SN} position. With a local \ac{RMS} noise of 25--30\,$\mu$Jy\,beam$^{-1}$, this corresponds to a nominal detection significance of $\sim37\sigma$ for a peak brightness of 1.1\,mJy\,beam$^{-1}$. Uncertainties associated with source deblending and persistent host-galaxy emission remain.

\begin{figure}[!ht]
\centering
\includegraphics[width=\linewidth]{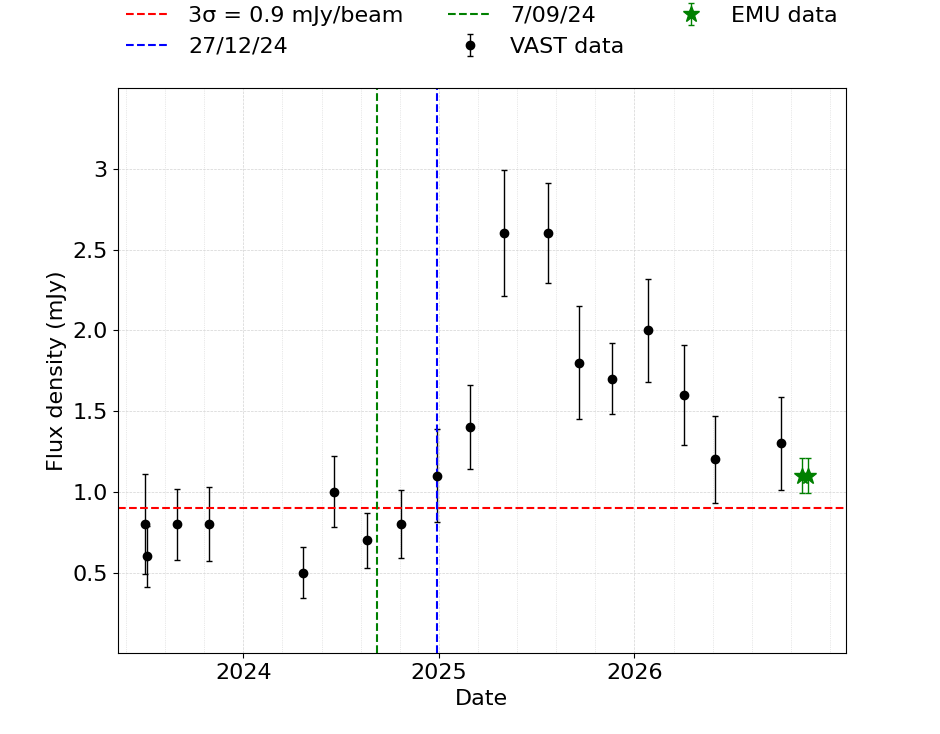}
\vskip-3mm
\caption{
Radio light curve of SN\,2024uwq from \ac{VAST} and \ac{EMU} (Table~\ref{Table:VAST}). The green dashed line marks the \ac{SN} discovery 7$^{\textrm {th}}$~September~2024, and the blue dashed line the 27$^{\textrm {th}}$~December~2024 \ac{VAST} observation. The horizontal dashed line marks the $3\sigma$ threshold for the noisiest \ac{VAST} epoch (0.90\,mJy\,beam$^{-1}$)
}
\vskip-3mm
\label{fig:3}
\end{figure}

We adopt a distance of $D=36.79\pm1.64$\,Mpc to NGC\,6902 from redshift-independent estimates compiled in \citet{2004AJ....128...16K}.
The maximum observed \ac{VAST} flux density of $S_{887.5}=2.6$\,mJy in May--July 2025 (Table~\ref{Table:VAST}; Figure~\ref{fig:3}) corresponds to a spectral luminosity of $L_{887.5}=(4.21\pm0.62)\times10^{27}$ \,erg\,s$^{-1}$\,Hz$^{-1}$, including the distance uncertainty.
Subtracting the pre-explosion baseline of $0.70\pm0.08$\,mJy (Section~\ref{subsec:vast}) gives an estimated peak \ac{SN} flux density of $S_{\textrm SN\,887.5}=1.90\pm0.31$\,mJy and luminosity of $L_{\textrm SN\,887.5}=(3.08\pm0.58)\times10^{27}$ \,erg\,s$^{-1}$\,Hz$^{-1}$, assuming a constant persistent contribution.

\section{DISCUSSION}
\label{sec:discussion}

\subsection{Low-frequency radio evolution}
\label{subsec:radioevolution}

The \ac{ASKAP} observations trace the radio evolution of SN\,2024uwq from before the explosion to more than two years afterwards. The 887.5-MHz emission increased from a pre-explosion baseline of $0.70\pm0.08$\,mJy to an observed maximum of $\sim2.6$\,mJy at 239--321 days after explosion (Figure~\ref{fig:3}). The two comparable measurements suggest a broad maximum, although the sampling cannot establish its precise epoch or duration.

The subsequent \ac{VAST} decline and continued 943-MHz \ac{EMU} detection in November 2026 indicate persistent radio emission. The evolution is consistent with synchrotron radiation from an expanding shock interacting with the \ac{CSM}, with early low-frequency emission potentially suppressed by synchrotron self-absorption and/or free--free absorption. The available data cannot distinguish these mechanisms or establish the optically thin transition. Although the measured flux densities include persistent neighbouring and host-galaxy emission, the post-explosion brightening and subsequent decline strongly support a variable
component associated with SN\,2024uwq.

 \subsection{Comparison with Type\,IIb \ac{SN}}
  \label{subsec:comparison}

Table~\ref{tab:IIbcomparison} compares the background-subtracted luminosity of SN\,2024uwq with representative measurements of SN\,1993J, SN\,2011dh and SN\,2013df at broadly comparable evolutionary phases \citep{Weiler2007,Yadav2016,Kamble2016}. At $\sim240$--320 days, SN\,2024uwq reaches $L_{887.5}\simeq3.08\times10^{27}$ \,erg\,s$^{-1}$\,Hz$^{-1}$, approximately 2.3, 7.5 and 6.1 times the respective luminosities of these objects.

\begin{table*}[ht!]
\small
\centering
\caption{
Representative low-frequency radio luminosities of Type\,IIb \ac{SN} at $\sim240$--350 days after explosion. Measurements are at different frequencies and epochs and do not necessarily represent radio maxima. For SN\,2024uwq, the background-subtracted luminosity is used. All values are derived from individual observations rather than fitted light curves.
}
\vskip-3mm
\begin{tabular}{lccccl}
\hline
Supernova &
$\nu$ &
Age &
$S_\nu$ &
$L_\nu$ &
Reference \\
&
(GHz) &
(days) &
(mJy) &
($10^{26}$\,erg\,s$^{-1}$\,Hz$^{-1}$) &
\\
\hline

SN\,1993J
& 1.400 & 264 & 86.3 & 13.6 & \citet{Weiler2007} \\

SN\,2011dh
& 1.386 & 343 & 4.86 & 4.10 & \citet{Yadav2016} \\

SN\,2013df
& 1.500 & 237 & 1.531 & 5.05 & \citet{Kamble2016} \\

SN\,2024uwq
& 0.8875 & 239--321 & 1.90 & 30.8 & This work \\

\hline
\end{tabular}

\label{tab:IIbcomparison}
\vskip-5mm
\end{table*}

These ratios are indicative rather than strictly frequency-matched, as the measurements span 887--1500\,MHz and different epochs. Spectral-index corrections are particularly uncertain near the absorption turnover and we retain the observed frequencies.
 
The diversity extends to progenitor properties. SN\,2013df originated from an extended yellow supergiant \citep[$R\sim545\,R_\odot$;][]{VanDyk2014}, whereas SN\,2024uwq likely had a more compact progenitor \citep[$R\sim10$--$60\,R_\odot$;][]{Subrayan2025}. Radio luminosity depends primarily on the \ac{CSM} density and shock properties rather than progenitor radius alone. Thus, the relatively high luminosity of SN\,2024uwq does not necessarily imply that it was intrinsically more luminous at matched frequencies and epochs.

 \subsection{Implications for the \ac{CSM}}
  \label{subsec:csm}

The delayed low-frequency maximum and prolonged radio emission indicate sustained ejecta--\ac{CSM} interaction. Assuming an illustrative shock velocity of $v_{\textrm {sh}}\sim10^4$\,km\,s$^{-1}$ without deceleration, the shock radius at 240--320 days is $R_{\textrm {sh}}\sim0.007$--$0.009$\,pc, increasing to $\sim0.023$\,pc by $\sim800$ days. For a representative progenitor wind velocity of $v_{\textrm {w}}=100$\,km\,s$^{-1}$, these radii correspond to material expelled approximately 65--90 and 220 years before explosion, respectively. These estimates are illustrative, as neither the shock velocity nor its deceleration is constrained.

The partially stripped progenitor of SN\,2024uwq may have experienced binary interaction \citep{Subrayan2025}, potentially producing a structured \ac{CSM}. However, the present radio observations do not require a departure from a smooth wind-like density profile or establish a discrete shell or enhanced mass-loss episode. A unique mass-loss rate cannot be determined without additional constraints on shock dynamics, magnetic fields, particle acceleration and absorption. Independent preliminary investigations have also considered this event \citep{Teixeira2026}. Further multi-frequency radio observations would help constrain the spectral evolution and progenitor mass-loss history.

\section{CONCLUSIONS}
\label{sec:conclusions}
\vskip-2mm
We report the serendipitous \ac{ASKAP} detection of the Type\,IIb supernova SN\,2024uwq in NGC\,6902. The radio emission coincides with the optical position within $0\farcs71$. Multi-epoch \ac{VAST} observations reveal substantial brightening, reaching 2.6\,mJy at 887.5\,MHz approximately 240--320 days after explosion, followed by a gradual decline. After subtracting the pre-explosion baseline, we estimate a peak \ac{SN} luminosity of $L_{\textrm {SN\,887.5}}=(3.08\pm0.58)\times10^{27}$\,erg\,s$^{-1}$\,Hz$^{-1}$. The continued \ac{EMU} detection at 943\,MHz in November 2026 indicates radio emission persisting for more than two years. This evolution is consistent with ongoing shock--\ac{CSM} interaction, although further multi-frequency observations are needed to constrain the absorption mechanisms and progenitor mass-loss history.

\vskip-5mm
\acknowledgements{
This scientific work uses data obtained from Inyarrimanha Ilgari Bundara, the CSIRO Murchison Radio-astronomy Observatory. We acknowledge the Wajarri Yamaji People as the Traditional Owners and native title holders of the Observatory site. CSIRO's ASKAP radio telescope is part of the Australia Telescope National Facility. Operation of ASKAP is funded by the Australian Government with support from the National Collaborative Research Infrastructure Strategy. ASKAP uses the resources of the Pawsey Supercomputing Research Centre. Establishment of ASKAP, Inyarrimanha Ilgari Bundara, the CSIRO Murchison Radio-astronomy Observatory and the Pawsey Supercomputing Research Centre are initiatives of the Australian Government, with support from the Government of Western Australia and the Science and Industry Endowment Fund.
}


\vskip-2mm

\newcommand\eprint{in press }

\bibsep=-2pt

\bibliographystyle{aa_url_saj}

{\small

\bibliography{SN2024uwq_saj}

@book{book1,
	author = {Filipovi{\'c}, M. D. and Tothill, N. F. H.},
	doi = {10.1088/2514-3433/ac087e},
	isbn = {978-0-7503-2340-6},
	publisher = {IOP},
	series = {2514-3433},
	title = {Principles of Multimessenger Astronomy},
	url = {https://dx.doi.org/10.1088/2514-3433/ac087e},
	year = {2021}}

@book{book2,
	doi = {10.1088/2514-3433/ac2256},
	editor = {Filipovi{\'c}, M. D. and Tothill, N. F. H.},
	isbn = {978-0-7503-2344-4},
	publisher = {IOP},
	series = {2514-3433},
	title = {Multimessenger Astronomy in Practice},
	url = {https://dx.doi.org/10.1088/2514-3433/ac2256},
	year = {2021}}

@ARTICLE{2022MNRAS.512..265F,
       author = {{Filipovi{\'c}}, M.~D. and {Payne}, J.~L. and {Alsaberi}, R.~Z.~E. and {Norris}, R.~P. and {Macgregor}, P.~J. and {Rudnick}, L. and {Koribalski}, B.~S. and {Leahy}, D. and {Ducci}, L. and {Kothes}, R. and {Andernach}, H. and {Barnes}, L. and {Boji{\v{c}}i{\'c}}, I.~S. and {Bozzetto}, L.~M. and {Brose}, R. and {Collier}, J.~D. and {Crawford}, E.~J. and {Crocker}, R.~M. and {Dai}, S. and {Galvin}, T.~J. and {Haberl}, F. and {Heber}, U. and {Hill}, T. and {Hopkins}, A.~M. and {Hurley-Walker}, N. and {Ingallinera}, A. and {Jarrett}, T. and {Kavanagh}, P.~J. and {Lenc}, E. and {Luken}, K.~J. and {Mackey}, D. and {Manojlovi{\'c}}, P. and {Maggi}, P. and {Maitra}, C. and {Pennock}, C.~M. and {Points}, S. and {Riggi}, S. and {Rowell}, G. and {Safi-Harb}, S. and {Sano}, H. and {Sasaki}, M. and {Shabala}, S. and {Stevens}, J. and {van Loon}, J. Th and {Tothill}, N.~F.~H. and {Umana}, G. and {Uro{\v{s}}evi{\'c}}, D. and {Velovi{\'c}}, V. and {Vernstrom}, T. and {West}, J.~L. and {Wan}, Z.},
        title = "{Mysterious odd radio circle near the large magellanic cloud - an intergalactic supernova remnant?}",
      journal = {\mnras},
         year = 2022,
        month = may,
       volume = {512},
       number = {1},
        pages = {265-284},
          doi = {10.1093/mnras/stac210},
archivePrefix = {arXiv},
       eprint = {2201.10026},
 primaryClass = {astro-ph.HE},
       adsurl = {https://ui.adsabs.harvard.edu/abs/2022MNRAS.512..265F}
}

@ARTICLE{2026PASA...43...43F,
       author = {{Filipovi{\'c}}, M.~D. and {Smeaton}, Z. and {Bradley}, A. and {Kothes}, R. and {Crawford}, E.~J. and {Ahmad}, A. and {Akahori}, T. and {Barnes}, L. and {Bordiu}, C. and {Dai}, S. and {Duchesne}, S.~W. and {Gordon}, Y. and {Gupta}, N. and {Hopkins}, A. and {Koribalski}, B.~S. and {Lazarevi{\'c}}, S. and {Leahy}, D. and {Luken}, K. and {Macgregor}, P. and {Mailvaganam}, A. and {Mehmood}, S. and {Norris}, R. and {Novaretti}, N. and {Park}, L. and {Riggi}, S. and {Riseley}, C. and {Rowell}, G. and {Sasaki}, M. and {Shabala}, S. and {Taziaux}, S. and {Tothill}, N. and {Uro{\v{s}}evi{\'c}}, D. and {Velovi{\'c}}, V. and {Vernstrom}, T. and {West}, J. and Z. {Tayyaba}},
        title = "{ASKAP EMU detection of an Odd Radio Circle (ORC) candidate: J094412─751016 (Anglerfish)}",
      journal = {\pasa},
         year = 2026,
        month = apr,
       volume = {43},
          eid = {e043},
        pages = {e043},
          doi = {10.1017/pasa.2026.10186},
archivePrefix = {arXiv},
       eprint = {2603.21467},
 primaryClass = {astro-ph.GA},
       adsurl = {https://ui.adsabs.harvard.edu/abs/2026PASA...43...43F}
}

@article{Weiler2007,
  author  = {Weiler, Kurt W. and Williams, Christopher L.
             and Panagia, Nino and Stockdale, Christopher J.
             and Kelley, Matthew T. and Sramek, Richard A.
             and Van Dyk, Schuyler D. and Marcaide, J. M.},
  title   = {Long-Term Radio Monitoring of {SN 1993J}},
  journal = {\apj},
  year    = {2007},
  volume  = {671},
  pages   = {1959--1980},
  doi     = {10.1086/523258},
  adsurl  = {https://ui.adsabs.harvard.edu/abs/2007ApJ...671.1959W}
}

@article{Krauss2012,
  author  = {Krauss, Miriam I. and Soderberg, Alicia M.
             and Chomiuk, Laura and Zauderer, B. Ashley
             and Brunthaler, Andreas and Bietenholz, Michael F.
             and Chevalier, Roger A. and Fransson, Claes
             and Rupen, Michael},
  title   = {{EVLA} Observations of the Radio Evolution of
             {SN 2011dh}},
  journal = {ApJL},
  year    = {2012},
  volume  = {750},
  pages   = {L40},
  doi     = {10.1088/2041-8205/750/2/L40},
  adsurl  = {https://ui.adsabs.harvard.edu/abs/2012ApJ...750L..40K}
}

@article{VanDyk2014,
  author  = {Van Dyk, Schuyler D. and
             Zheng, WeiKang and
             Fox, Ori D. and
             Cenko, S. Bradley and
             Clubb, Kelsey I. and
             Filippenko, Alexei V. and
             Foley, Ryan J. and
             Miller, Adam A. and
             Smith, Nathan and
             Kelly, Patrick L. and
             Lee, William H. and
             Ben-Ami, Sagi and
             Gal-Yam, Avishay},
  title   = {The Type {IIb} Supernova {2013df} and Its Cool
             Supergiant Progenitor},
  journal = {AJ},
  year    = {2014},
  volume  = {147},
  pages   = {37},
  doi     = {10.1088/0004-6256/147/2/37}
}

@article{Maeda2015,
  author  = {Maeda, Keiichi and Hattori, Takatoshi
             and Milisavljevic, Dan and Folatelli, Gaston
             and Drout, Maria R. and Kuncarayakti, Hanindyo
             and Margutti, Raffaella and Kamble, Atish
             and Soderberg, Alicia and Tanaka, Masaomi
             and Kawabata, Miho and Kawabata, Koji S.
             and Yamanaka, Masayuki and Nomoto, Ken'ichi
             and Kim, Joon Hyeop and Simon, Joshua D.
             and Phillips, M. M. and Parrent, Jerod
             and Nakaoka, Tatsuya and Moriya, Takashi J.
             and Suzuki, Akihiro and Takaki, Kana
             and Ishigaki, Mihoko and Sakon, Itsuki
             and Tajitsu, Akito and Iye, Masanori},
  title   = {Type {IIb} Supernova {2013df} Entering into an
             Interaction Phase: A Link between the Progenitor
             and the Mass Loss},
  journal = {ApJ},
  year    = {2015},
  volume  = {807},
  pages   = {35},
  doi     = {10.1088/0004-637X/807/1/35},
  adsurl  = {https://ui.adsabs.harvard.edu/abs/2015ApJ...807...35M}
}

@article{Subrayan2025,
  author  = {Subrayan, Bhagya M. and Sand, David J.
             and Bostroem, K. Azalee and Jha, Saurabh W.
             and Ravi, Aravind P. and Schwab, Michaela
             and Andrews, Jennifer E. and Hosseinzadeh, Griffin
             and Valenti, Stefano and Dong, Yize
             and Pearson, Jeniveve and Shrestha, Manisha
             and Kwok, Lindsey A. and Hoang, Emily
             and Rho, Jeonghee and Park, Seong Hyun
             and Yoon, Sung-Chul and Geballe, T. R.
             and Haislip, Joshua and Janzen, Daryl
             and Kouprianov, Vladimir and Mehta, Darshana
             and Meza Retamal, Nicol{\'a}s
             and Reichart, Daniel E. and Andrews, Moira
             and Farah, Joseph and Newsome, Megan
             and Howell, D. Andrew and McCully, Curtis},
  title   = {Early Shock Cooling Observations and Progenitor
             Constraints of Type {IIb} Supernova {SN 2024uwq}},
  journal = {ApJL},
  year    = {2025},
  volume  = {990},
  pages   = {L68},
  doi     = {10.3847/2041-8213/adfe52},
  adsurl  = {https://ui.adsabs.harvard.edu/abs/2025ApJ...990L..68S}
}

@ARTICLE{2025PASA...42...71H,
       author = {{Hopkins}, A. and {Kapinska}, A. and {Marvil}, J. and {Vernstrom}, T. and {Collier}, J. and {Norris}, R. and {Gordon}, Y. and {Duchesne}, S. and {Rudnick}, L. and {Gupta}, N. and {Carretti}, E. and {Anderson}, C. and {Dai}, S. and {G{\"u}rkan}, G. and {Parkinson}, D. and {Prandoni}, I. and {Riggi}, S. and {Shekhar Saraf}, C. and {Ma}, Yik Ki and {Filipovi{\'c}}, M.~D. and {Umana}, G. and {Bahr-Kalus}, B. and {Koribalski}, B.~S and {Lenc}, E. and {Ingallinera}, A. and {Afonso}, J. and {Ahmad}, A. and {Ahmed}, U.~T. and {Alexander}, E. and {Andernach}, H. and {Asorey}, J. and {Battisti}, A.~J. and {Bilicki}, M. and {Botteon}, A. and {Brown}, M. and {Br{\"u}ggen}, M. and {Cowley}, M. and {Dage}, K. and {Hale}, C.~L. and {Hardcastle}, M. and {Kothes}, R. and {Lazarevi{\'c}}, S. and {Lin}, Y. and {Luken}, K. and {Moss}, J. and {Prathap}, P.~K. Jahang and {ur Rahman}, S.~F. and {Reiprich}, T. and {Riseley}, C. and {Salvato}, M. and {Seymour}, N. and {Shabala}, S. and {Smith}, D. and {Vaccari}, M. and {van Loon}, J.~Th. and {Wong}, O.~I.~I. and {Zainal Alsaberi}, R. and {Asher}, A. and {Ball}, B. and {Barbosa}, D. and {Biava}, N. and {Bradley}, A. and {Carvajal}, R. and {Crawford}, E.~J. and {Galvin}, T.~J. and {Huynh}, M. and {Leahy}, D. and {Matute}, I. and {Moss}, V. and {Pappalardo}, C. and {Smeaton}, Z. and {Velovi{\'c}}, V. and {Zafar}, T.},
        title = "{The Evolutionary Map of the Universe: A new radio atlas for the southern hemisphere sky}",
      journal = {\pasa},
         year = 2025,
        month = may,
       volume = {42},
          eid = {e071},
        pages = {e071},
          doi = {10.1017/pasa.2025.10042},
archivePrefix = {arXiv},
       eprint = {2505.08271},
 primaryClass = {astro-ph.GA},
       adsurl = {https://ui.adsabs.harvard.edu/abs/2025PASA...42...71H}
}

@misc{guzman2019,
  author       = {Guzman, J. and Whiting, M. and Voronkov, M. and Mitchell, D. and Ord, S. and Collins, D. and Marquarding, M. and Lahur, P. and Maher, T. and van Diepen, G. and Bannister, K. and Wu, X. and Lenc, E. and Khoo, J. and Bastholm, E.},
  year         = {2019},
  title        = {ASKAP Science Data Processor software -- ASKAPsoft Version 0.23.2},
  howpublished = {CSIRO Data Collection},
       adsurl = {https://ui.adsabs.harvard.edu/abs/2019ascl.soft12003G},
  doi          = {10.25919/5c6277c45033b}
}

@ARTICLE{TNS2024uwq,
       author = {{Bostroem}, K.~A.},
        title = "{Global SN Project Transient Classification Report for 2024-09-17}",
      journal = {Transient Name Server Classification Report},
         year = 2024,
        month = sep,
       volume = {2024-3548},
        pages = {1},
       adsurl = {https://scixplorer.org/abs/2024TNSCR3548....1B}
}

@ARTICLE{2004AJ....128...16K,
       author = {{Koribalski}, B.~S. and {Staveley-Smith}, L. and {Kilborn}, V.~A. and {Ryder}, S.~D. and {Kraan-Korteweg}, R.~C. and {Ryan-Weber}, E.~V. and {Ekers}, R.~D. and {Jerjen}, H. and {Henning}, P.~A. and {Putman}, M.~E. and et al.},
        title = "{The 1000 Brightest HIPASS Galaxies: H I Properties}",
      journal = {\aj},
         year = 2004,
        month = jul,
       volume = {128},
       number = {1},
        pages = {16-46},
          doi = {10.1086/421744},
archivePrefix = {arXiv},
       eprint = {astro-ph/0404436},
 primaryClass = {astro-ph},
       adsurl = {https://scixplorer.org/abs/2004AJ....128...16K}
}

@article{Yadav2016,
  author  = {Yadav, Naveen and
             Ray, Alak and
             Chakraborti, Sayan},
  title   = {Low-frequency radio observations of
             {SN 2011dh} and the evolution of its
             post-shock plasma properties},
  journal = {MNRAS},
  year    = {2016},
  volume  = {459},
  pages   = {595--602},
  doi     = {10.1093/mnras/stw594},
  adsurl  = {https://ui.adsabs.harvard.edu/abs/2016MNRAS.459..595Y}
}

@article{Kamble2016,
  author  = {Kamble, Atish and
             Margutti, Raffaella and
             Soderberg, Alicia M. and
             Chakraborti, Sayan and
             Fransson, Claes and
             Chevalier, Roger A. and
             Powell, Diana and
             Milisavljevic, Dan and
             Parrent, Jerod and
             Bietenholz, Michael F.},
  title   = {Progenitors of Type {IIb} Supernovae
             in the Light of Radio and {X-Rays}
             from {SN 2013df}},
  journal = {ApJ},
  year    = {2016},
  volume  = {818},
  pages   = {111},
  doi     = {10.3847/0004-637X/818/2/111},
  adsurl  = {https://ui.adsabs.harvard.edu/abs/2016ApJ...818..111K}
}

@article{Murphy2021,
  author  = {Murphy, Tara and Kaplan, David L. and Stewart, Adam J.
             and O'Brien, Andrew and Lenc, Emil and Pintaldi, Sergio
             and Pritchard, Joshua and Dobie, Dougal and Fox, Archibald
             and Leung, James K. and An, Tao and Bell, Martin E.
             and Broderick, Jess W. and Chatterjee, Shami
             and Dai, Shi and d'Antonio, Daniele and Doyle, J. Gerry
             and Gaensler, B. M. and Heald, George and Horesh, Assaf
             and Jones, Megan L. and McConnell, David and Moss, Vanessa A.
             and Raja, Wasim and Ramsay, Gavin and Ryder, Stuart
             and Sadler, Elaine M. and Sivakoff, Gregory R.
             and Wang, Yuanming and Wang, Ziteng and Wheatland, Michael S.
             and Whiting, Matthew and Allison, James R.
             and Anderson, C. S. and Ball, Lewis and Bannister, K.
             and Bock, D. C.-J. and Bolton, R. and Bunton, J. D.
             and Chekkala, R. and Chippendale, A. P. and Cooray, F. R.
             and Gupta, N. and Hayman, D. B. and Jeganathan, K.
             and Koribalski, B. and Lee-Waddell, K.
             and Mahony, Elizabeth K. and Marvil, J.
             and McClure-Griffiths, N. M. and Mirtschin, P.
             and Ng, A. and Pearce, S. and Phillips, C.
             and Voronkov, M. A.},
  title   = {The {ASKAP} Variables and Slow Transients ({VAST})
             Pilot Survey},
  journal = {\pasa},
  year    = {2021},
  volume  = {38},
  pages   = {e054},
  doi     = {10.1017/pasa.2021.44}
}

@misc{Teixeira2026,
  author       = {{Teixeira}, Annalisa and
                  {Drout}, Maria and
                  {Leung}, James and
                  {Vanderwoude}, Shannon},
  title        = "{SN2024uwq and the Evolutionary History of Type IIb Supernovae}",
  year         = 2026,
  howpublished = {Poster presented at the CASCA Emerging Researchers Showcase, 28 October 2026},
  adsurl          = {https://nyx.physics.mcgill.ca/event/587/contributions/3701/}
}

@ARTICLE{2025PASA...42...91G,
       author = {{Gaensler}, B.~M. and {Heald}, G.~H. and {McClure-Griffiths}, N.~M. and {Anderson}, C.~S. and {Van Eck}, C.~L. and {West}, J.~L. and {Thomson}, A.~J.~M. and {Leahy}, J.~P. and {Rudnick}, L. and {Ma}, Y.~K. and {Akahori}, T. and {G{\"u}rkan}, G. and {Landecker}, T.~L. and {Mao}, S.~A. and {O'Sullivan}, S.~P. and {Raja}, W. and {Sun}, X. and {Vernstrom}, T. and {Baidoo}, L. and {Carretti}, E. and {Taylor}, A.~R. and {Willis}, A.~G. and {Osinga}, E. and {Livingston}, J.~D. and {Alexander}, E.~L. and {Alonso-L{\'o}pez}, D. and {Amaral}, A.~D. and {An}, T. and {Bracco}, A. and {Bradbury}, S. and {Br{\"u}ggen}, M. and {Eswaraiah}, C. and {En{\ss}lin}, T. and {Galvin}, T.~J. and {Haverkorn}, M. and {Hopkins}, A.~M. and {Hutschenreuter}, S. and {Ideguchi}, S. and {Jaswanth}, S. and {Jung}, S.~L. and {Kaczmarek}, J.~F. and {Kothes}, R. and {Lazarevi{\'c}}, S. and {Leahy}, D. and {Loi}, F. and {Marvil}, J.~R. and {Norris}, R. and {Pandhi}, A. and {Price}, J.~M. and {Riseley}, C.~J. and {Ryder}, P. and {Seta}, A. and {Shaw}, V. and {Shen}, A.~X. and {Sobey}, C. and {Stil}, J. and {Stuardi}, C. and {Upasana}, G. and {Vanderwoude}, S. and {Velovi{\'c}}, V.},
        title = "{The Polarisation Sky Survey of the Universe's Magnetism (POSSUM): Science goals and survey description}",
      journal = {\pasa},
         year = 2025,
        month = jun,
       volume = {42},
          eid = {e091},
        pages = {e091},
          doi = {10.1017/pasa.2025.10031},
archivePrefix = {arXiv},
       eprint = {2505.08272},
 primaryClass = {astro-ph.GA},
       adsurl = {https://ui.adsabs.harvard.edu/abs/2025PASA...42...91G}
}
}

\newcommand{\lat}[1]{\textrm{#1}}


\begin{strip}
\vskip-4cm
{\ }

\naslov{\lat{{\bf ASKAP}} DETEKCIJA SUPERNOVE TIPA\,\lat{{\bf IIb}} \lat{{\bf SN\,2024uwq}} U GALAKSIJI NGC\,6902}
\vskip-5mm

\authors{
M. D. Filipovi{\' c}$^1$, 
A. Brunetti$^{1,2}$,
R. Z. E. Alsaberi$^{1}$,
A. C. Bradley$^{1,3}$,
}
\authors{
R. Kothes$^{4,5}$,
S. F. Rahman$^{6}$
G. Rowell$^{7}$,
Z. J. Smeaton$^{1,3}$
D. Uro\v sevi\'c$^{8}$,
}



\address{$^{1}$Western Sydney University, Locked Bag 1797, Penrith South DC, NSW 2751, Australia}
\address{$^{2}$Dipartimento di Fisica, Università di Torino, via P. Giuria 1, I–10125 Torino, Italy}
\address{$^{3}$Australia Telescope National Facility, CSIRO, Space and Astronomy, PO Box 76, Epping, NSW 1710, Australia}
\address{$^{4}$Dominion Radio Astrophysical Observatory, Herzberg Astronomy \& Astrophysics, National Research Council Canada, 717 White Lake Road, Kaleden, BC V0H1K0, Canada}
\address{$^{5}$Department of Physics, University of Alberta, Edmonton, Alberta, T6G 2E1, Canada}
\address{$^{6}$SBASSE at Lahore University of Management Sciences, LUMS, 54792, Lahore, Pakistan}
\address{$^{7}$School of Physics, Chemistry and Earth Sciences, The University of Adelaide, Adelaide, 5005, Australia}
\address{$^{8}$Department of Astronomy, Faculty of Mathematics, University of Belgrade, Studentski trg 16, 11000 Belgrade, Serbia}





\centerline{{\rrm UDK} \udc}


\vskip-1mm

\centerline{\rit Originalni nauqni rad}

\vskip-.3cm

\baselineskip=3.8truemm

\begin{multicols}{2}

{
\rrm

Prikazujemo sluqajno otkri{\cc}e radio-zraqenja supernove tipa\,\lat{IIb}, \lat{SN\,2024uwq}, u galaksiji \lat{NGC\,6902}, na osnovu posmatranja radio-teleskopom \lat{ASKAP} u okviru pregleda \lat{VAST} i \lat{EMU}.
Posmatranja \lat{VAST} na 887.5\,\lat{MHz} pokazuju porast radio-sjaja do 2.6\,\lat{mJy} 240--320 dana nakon eksplozije, pra{\cc}en postepenim opadawem. Za uda{\lj}enost od $36.79\pm1.64$\,\lat{Mpc}, posmatrana spektralna luminoznost iznosi $L_{887.5}=(4.21\pm0.62)\times10^{27}$ \,\lat{erg\,s$^{-1}$\,Hz$^{-1}$}.
Uz pretpostavku stalnog doprinosa radio-zraqenja pre eksplozije od $0.70\pm0.08$\,\lat{mJy}, procenjena maksimalna gustina fluksa supernove iznosi $1.90\pm0.31$\,\lat{mJy}, odnosno $L_{\textrm {SN\,887.5}}=(3.08\pm0.58)\times10^{27}$ \,\lat{erg\,s$^{-1}$\,Hz$^{-1}$}.
Posmatranja \lat{EMU} na 943\,\lat{MHz} potvr{\dj}uju radio-zraqnje u novembru 2026. godine, vi{\ss}e od dve godine nakon eksplozije. Uoqena evolucija je u skladu sa sinhrotronskim zraqenjem nastalim usled dugotrajne interakcije udarnog talasa supernove sa cirkumstelarnom materijom.

{\ }

}

\end{multicols}

\end{strip}


\end{document}